\IfFileExists{revtex4-2.cls}{%
  \documentclass[aps,prd,twocolumn,10pt,nofootinbib]{revtex4-2}
  \newif\ifrevtex\revtextrue
}{%
  \documentclass[10pt,twocolumn]{article}
  \usepackage[a4paper,margin=1.8cm,columnsep=0.6cm]{geometry}
  \usepackage{mathptmx}
  \usepackage[font=small,labelsep=period]{caption}
  \newif\ifrevtex\revtexfalse
}

\usepackage{amsmath,amssymb,bm}
\usepackage{graphicx}
\usepackage{booktabs}
\usepackage{xcolor}
\usepackage{tikz}
\usetikzlibrary{arrows.meta,positioning,shapes.misc}
\usepackage[colorlinks=true,linkcolor=blue!50!black,citecolor=blue!50!black,urlcolor=blue!50!black]{hyperref}

\ifrevtex\else
  \makeatletter
  \newsavebox\absbox
  \renewenvironment{abstract}{\global\setbox\absbox\vbox\bgroup\hsize=0.86\textwidth\small
     \noindent\textbf{Abstract.}\ }{\egroup}
  \def\@affil{}\newcommand{\affiliation}[1]{\gdef\@affil{#1}}
  \def\@email{}\newcommand{\email}[1]{\gdef\@email{#1}}
  \renewcommand{\maketitle}{\twocolumn[{\begin{center}
     {\Large\bfseries\@title\par}\vspace{8pt}
     {\large\@author\par}\vspace{3pt}
     {\small\itshape\@affil\par}
     \ifx\@email\empty\else{\small\ttfamily\@email\par}\fi
     \vspace{10pt}\usebox\absbox\vspace{14pt}\end{center}}]}
  \AtBeginDocument{\renewcommand{\hbar}{{\mathchar'26\mkern-9mu h}}}
  \newenvironment{ruledtabular}{\small}{}
  \newenvironment{acknowledgments}{\section*{Acknowledgments}}{}
  \makeatother
\fi

\newcommand{\chie}{\chi_e}
\newcommand{\ES}{E_{\rm S}}
\newcommand{\Leff}{L_{\rm eff}}

\newcommand{\dd}{\mathrm{d}}

\begin{document}

\title{A new route to verifying Strong-Field QED}

\author{Mostafa Behtouei}
\affiliation{CLPU, Centro de L\'aseres Pulsados, Salamanca, Spain}

\begin{abstract}
Strong-field quantum electrodynamics (QED) predicts that the quantum vacuum behaves as a nonlinear
optical medium under extremely intense electromagnetic fields. Although these effects have been
predicted for decades, they remain only partially verified. Nonlinear Compton scattering has been
observed in electron--laser collisions, but vacuum birefringence has not yet been measured with real
photons, and nonperturbative pair creation remains untested. The expected signals are exceedingly weak,
and in present experiments the shot-to-shot uncertainty of the field actually experienced by the probe is
often larger than the quantum effect being tested. Verifying strong-field QED therefore requires not only
higher intensity, but also an interaction environment in which the measured observable can be compared
with the QED prediction and distinguished from the classical one with quantified significance. Here we
propose such a route, based on structured relativistic plasmas that optimise the effective interaction
length, phase coherence and electromagnetic-field stability rather than relying exclusively on laser
intensity. Starting from a unified Maxwell--plasma--Heisenberg--Euler action, we derive the conditions
under which a structured plasma supports verification. These include the interaction geometry that
allows a QED phase to accumulate coherently over the effective interaction length, the resulting gain
from plasma guiding, the phase-matching and Floquet mode-coupling conditions in periodically structured
channels, a bound on the classical plasma background, and a verification figure of merit that accounts
for the shot-to-shot spread of the quantum nonlinearity parameter. This perspective outlines a realistic
roadmap that begins at plasma-wakefield facilities such as SPARC\_LAB at INFN-LNF and
EuPRAXIA@SPARC\_LAB, AWAKE at CERN and FACET-II at SLAC, progresses through high-power laser
laboratories such as CLPU, and continues to multi-petawatt facilities such as ELI, Apollon and SEL. It
connects to dedicated strong-field QED experiments such as E-320 at FACET-II, LUXE at DESY and the
vacuum-birefringence programme at HIBEF at the European XFEL, and ultimately extends to future exawatt
systems capable of probing the nonlinear quantum vacuum directly.
\end{abstract}

\maketitle

\section{Introduction}

For nearly a century, quantum electrodynamics has stood as one of the most successful theories in
physics, describing the interaction of light and matter with extraordinary precision. Yet one of its
most remarkable predictions remains only partially verified: under sufficiently intense electromagnetic fields,
approaching the critical (Schwinger) field $\ES=m_e^2c^3/(e\hbar)\simeq1.32\times10^{18}$~V/m, the vacuum itself is
expected to behave as a nonlinear optical medium~\cite{Heisenberg1936,Schwinger1951,DiPiazza2012,Fedotov2023}.
Empty space is then no longer passive: it should exhibit vacuum birefringence, photon--photon
scattering, nonlinear polarisation and, ultimately, electron--positron pair production~\cite{Dittrich2000,Marklund2006}.
These effects constitute one of the last major frontiers of laboratory tests of QED.\\
The difficulty is not theoretical but experimental. The predicted signatures are extraordinarily weak
and remain hidden beneath much stronger classical electromagnetic and plasma processes. The SLAC
E144 experiment~\cite{Bula1996,Burke1997} and, more recently, all-optical collisions between
laser-wakefield-accelerated electrons and petawatt pulses~\cite{Cole2018,Poder2018,Mirzaie2024} have
entered the nonlinear regime. The E-320 experiment at FACET-II, colliding $\sim$10~GeV electrons with a
10~TW laser, has reported a strongly nonlinear Compton signal and an intensity-dependent red shift of the
Compton edges, with efforts under way towards nonlinear Breit--Wheeler pair creation~\cite{Yakimenko2019,Salgado2022,E320AAC2026}.
LUXE at DESY is planned for precision measurements in electron--laser and photon--laser
collisions~\cite{LUXE2021}, and the BIREF@HIBEF collaboration aims at the first measurement of vacuum
birefringence with real photons at the European XFEL~\cite{HIBEF2024}. Nonlinear Compton scattering has thus
been observed, but vacuum birefringence has not yet been measured with real photons and
nonperturbative pair creation remains untested. For decades, however, the dominant strategy has been to build increasingly powerful
lasers: if the signal is too small, increase the intensity. Multi-petawatt facilities such as ELI,
Apollon and SEL embody this philosophy.\\
This approach has produced remarkable advances, but it raises a question: is laser intensity the
only parameter that determines our ability to verify strong-field QED? Recent experiments suggest
not. A major limitation of these experiments is that the field actually experienced by each probe particle
is not known with sufficient precision. Shot-to-shot fluctuations in laser timing, pointing and
focal-spot quality, together with the energy spread and pointing jitter of the electron beam, change
the overlap between probe and laser from one shot to the next. As a result, the quantum parameter
$\chi_e$ varies by amounts that can exceed the quantum corrections under
study~\cite{Cole2018,Poder2018,Blackburn2020}. In this situation a measured deviation from the classical
prediction cannot be attributed unambiguously to QED, because it may equally arise from an unknown
variation of the field. The precision of a strong-field QED test is therefore limited less by the
available intensity than by how well the interaction itself is controlled and characterised.
Simply increasing the intensity does not remove this limitation and can even make it worse. Tighter
focusing raises the peak field, but it also shortens the Rayleigh length, so the high-field region
becomes smaller and the overlap with the probe more sensitive to timing and pointing jitter. This
highlights the difference between observing a strong-field effect and verifying it. Observation only
requires a signal above background, whereas verification requires a quantitative comparison between
measurement and prediction, in which the classical expectation is excluded with a stated significance
and the field experienced by the probe is known on every shot.\\
Ultra-intense laser and beam interactions naturally generate relativistic plasmas containing channels,
density gradients, periodic structures and localised electromagnetic fields. Rather than viewing these
structures as by-products, we propose to use them as controllable electromagnetic environments
that are part of the measurement itself. The central idea is not to amplify the QED interaction, the
underlying physics is unchanged, but to (a) extend the effective interaction length, $\Leff$, over which
the field remains strong, (b) preserve the phase coherence required for weak contributions to
accumulate, (c) stabilise the trajectories of relativistic electrons and the overlap between probe and
field, and (d) provide compact, ultrashort, intrinsically synchronised electron beams and plasma
lenses~\cite{Esarey2009,Pompili2021,Pompili2022,Pompili2017,Pompili2018}. In this sense structured
plasmas play a role similar to optical cavities or waveguides in photonics~\cite{Joannopoulos2008,Russell2003}.
They do not change the physical process, but they greatly improve the conditions under which an
extremely weak signal can be measured and compared with theory.\\
A second purpose of this paper is to make the concept quantitative. In Sec.~\ref{sec:theory} we first
show that a QED contribution can accumulate coherently over the effective interaction length $L_{\rm eff}$
only in specific geometries, namely when a counter-propagating photon probe or an ultra-relativistic
electron beam interacts with the guided field, and not when a single laser pulse propagates on its own.
For these geometries we derive the gain in effective interaction length that plasma guiding provides
relative to a vacuum focus, and identify the regime of pulse duration and focal spot in which this gain
becomes significant. We then obtain the phase-matching and mode-coupling conditions that a periodically
structured plasma channel must satisfy, so that the QED signal grows coherently while the guided laser
field remains stable and uniform along the channel. We also derive an upper bound on the plasma density,
below which the birefringence of the plasma itself remains smaller than the QED effect. Finally, we
combine these results in a verification figure of merit, which states when a measured signal can be
attributed to QED with quantified significance, taking into account experimental errors, the classical
plasma response and the shot-to-shot spread of the quantum parameter $\chi_e$. Section~\ref{sec:roadmap}
presents the staged experimental roadmap, Sec.~\ref{sec:params} gives the estimated parameters, and
Sec.~\ref{sec:conclusions} summarises our conclusions.

\section{Experimental roadmap}\label{sec:roadmap}

\begin{figure*}[t]
\centering
\includegraphics[width=0.95\textwidth]{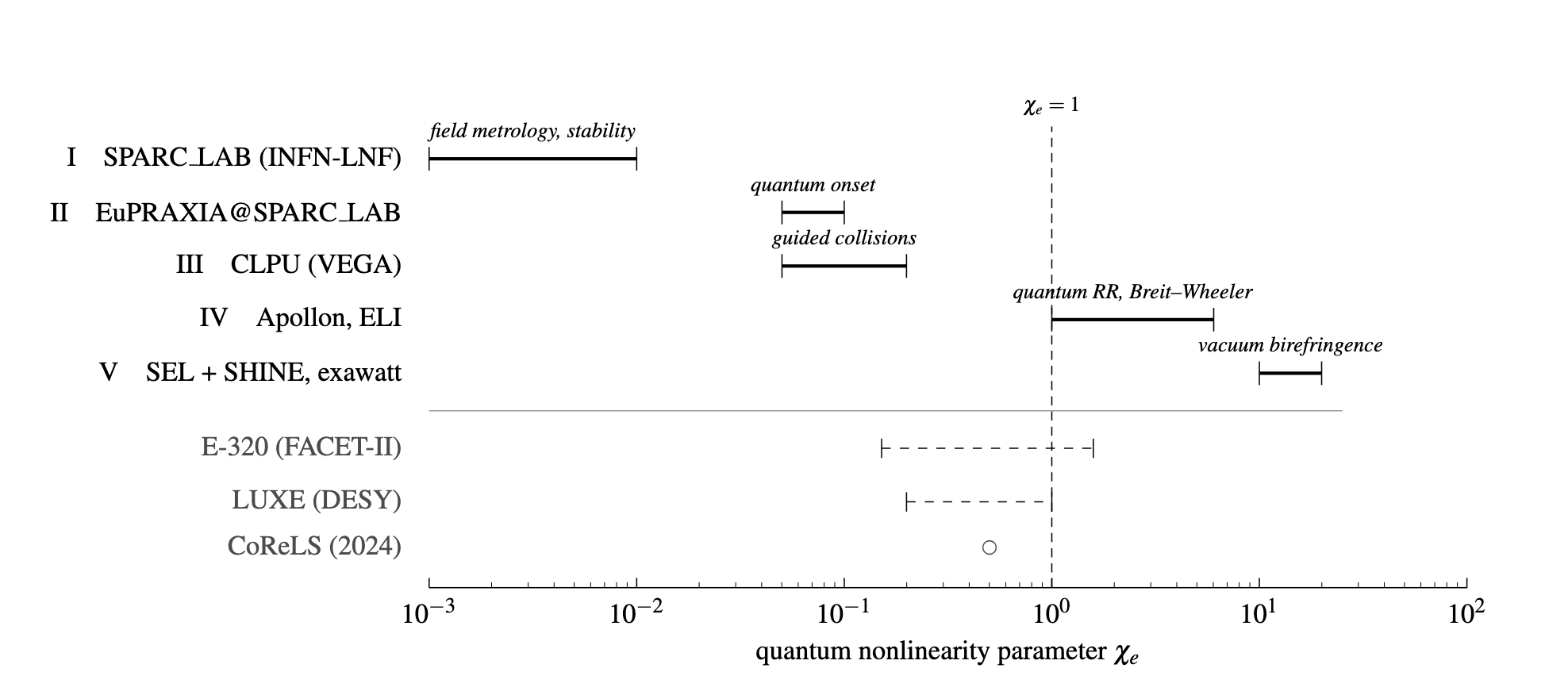}
\caption{Staged roadmap towards the verification of strong-field QED, shown as the range of the quantum
parameter $\chi_e$ accessible at each stage (solid lines), estimated from Eq.~(\ref{eq:chi}) with the parameters
of Table~\ref{tab:params}. The main physics objective of each stage is indicated above its range. Dashed lines
and the open circle show existing or planned electron--laser experiments with conventional or all-optical
accelerators, which serve as independent benchmarks. AWAKE and HIBEF are discussed in the text.}
\label{fig:roadmap}
\end{figure*}

The concept is intended to evolve through a sequence of increasingly ambitious platforms
(Fig.~\ref{fig:roadmap}). Rather than attempting to observe quantum-vacuum nonlinearities in a single
experiment, the roadmap progressively validates each mechanism that enters the verification
criterion of Sec.~\ref{sec:verification}, so that each stage delivers a self-contained result while building
the foundation for the next.

Stage I: SPARC\_LAB (INFN-LNF).
The first stage naturally begins at SPARC\_LAB, which combines a high-brightness 150~MeV
photoinjector~\cite{Ferrario2013}, a beam-driven plasma wakefield module in driver--witness
configuration that has demonstrated energy-spread compensation and FEL lasing~\cite{Pompili2021,Pompili2022,Galletti2022},
active plasma lenses~\cite{Pompili2017,Pompili2018}, and the synchronised 200~TW, 25~fs FLAME
laser~\cite{Galletti2024}. Although the fields of present plasma wakefield accelerators remain far below
those required for vacuum nonlinearities, they are exceptionally suited to study the plasma processes
on which the concept rests. The driver beam produces longitudinal and transverse density structures,
while the witness beam propagates through these organised fields with high reproducibility. This
enables systematic studies of beam coherence, phase stability, plasma-wave evolution and radiation
emission. Three concrete objectives define the stage: (a) nonlinear inverse Compton scattering of the
plasma-processed beam on FLAME at $a_0\gtrsim1$, using the harmonic structure and red-shift of the
Compton edge as an in situ gauge of the experienced field; (b) quantifying the reduction of the
spread $\sigma_\chi$ achievable with plasma-lens focusing and femtosecond synchronisation; and (c)
characterising gas-filled capillary discharges as waveguides, benchmarking magnetohydrodynamic
models of the channel~\cite{Bobrova2001}. Stage~I establishes the field metrology on which
verification relies.

Stage II: EuPRAXIA@SPARC\_LAB and PACRI.
Building on these studies, the concept evolves within the EuPRAXIA infrastructure~\cite{Ferrario2018,EuPRAXIA2020}
and the PACRI initiative, which develop user-oriented plasma accelerators with higher beam quality,
stability and diagnostics. EuPRAXIA@SPARC\_LAB will deliver $\sim$1~GeV electrons from a PWFA stage.
Colliding these beams with FLAME at $a_0\sim5$--$7$ gives $\chie\sim0.05$--$0.1$, where quantum recoil
modifies the emitted spectrum at the level of $\chie$. The result is the first test of the
classical-to-quantum transition in nonlinear Compton scattering with a plasma-accelerated beam of
accelerator quality, a direct check of whether plasma beams reach the phase-space control required
for precision verification.

Stage III: CLPU.
The second class of platforms is high-power laser facilities such as CLPU. Unlike beam-driven
wakefields, high-intensity lasers give direct control over the generation of relativistic plasmas and
allow plasma channels, density gradients and periodic structures to be created optically. The VEGA
system provides three synchronised arms (20~TW, 200~TW and 1~PW, $\sim$30~fs)~\cite{Volpe2019}, with
VEGA-3 focused to $\sim\!2.5\times10^{20}$~W/cm$^2$ ($a_0\simeq11$)~\cite{Ehret2023}. The objective is the
experimental demonstration that controlled plasma structures extend $\Leff$, preserve field coherence and
stabilise the interaction: the 200~TW arm drives an LWFA electron source (demonstrated up to
$\sim$0.5~GeV~\cite{Volpe2019}), while the petawatt arm is coupled into a plasma channel and the
distribution of $\chie$ inferred from the Compton spectra is compared with that of a vacuum focus of equal
peak intensity. Operation at 1~Hz provides the statistics ($\gtrsim\!10^3$ shots per configuration) that a
verification measurement requires, together with the diagnostics of plasma evolution, harmonic
generation and polarisation-resolved $\gamma$-ray emission~\cite{Xie2026} needed later.

Stage IV: multi-petawatt facilities.
Once the plasma mechanisms are demonstrated, the concept progresses to Apollon~\cite{Papadopoulos2016,Yao2024},
ELI-NP~\cite{Tanaka2020} and ELI Beamlines, where $10^{22}$--$10^{23}$~W/cm$^2$ and multi-GeV LWFA beams give
$\chie\simeq2$--$6$ and $R_c\gtrsim1$: the quantum radiation-dominated regime and Breit--Wheeler pair
creation~\cite{Ridgers2012,Blackburn2020}. All-optical collisions at CoReLS have reached
$\chie\approx0.5$~\cite{Mirzaie2024}, showing the feasibility of this step. Structured plasmas now provide the
optimised environment of Sec.~\ref{sec:theory}: a guided, longitudinally uniform high-field region for
spectral and rate measurements at known $\chie$, and for the longer pulses of the ELI L4 class a
non-trivial gain in $\Leff$.

Stage V: 100~PW and exawatt systems.
SEL in Shanghai, currently under construction as part of the SHINE facility~\cite{Zhao2024}, is designed to couple a 100~PW laser to the 8~GeV SHINE XFEL (3--25~keV) and to exceed
$10^{23}$~W/cm$^2$~\cite{Cartlidge2018}. Here $\chie\approx20$, and XFEL photons provide the polarisation-pure
probe required for a direct verification of vacuum birefringence~\cite{Heinzl2006,Schlenvoigt2016,HIBEF2024}.
Future exawatt systems would approach $E_0\to\ES$. By this stage the plasma control techniques,
diagnostics and optimisation strategies of the earlier phases would already be validated,
substantially reducing the uncertainties of the final measurement. The objective is not to modify QED,
but to create conditions in which its extremely small signatures are sufficiently coherent and stable to
emerge above the classical background and to be compared with the prediction.

In addition to the facilities above, the roadmap includes complementary facilities and dedicated
strong-field QED experiments. AWAKE at CERN demonstrated in its first run that a 400~GeV proton bunch
can drive plasma wakefields that accelerate externally injected electrons from 20~MeV to
$\sim$2~GeV~\cite{AWAKE2018}. Its second run aims at stable GV/m gradients, emittance preservation and
plasma sources scalable to hundreds of metres, and strong-field QED is among the applications considered
for the resulting beams~\cite{AWAKE2022}. AWAKE is therefore the natural long-distance counterpart of
Stages~I--II for studying stability and coherence over very long plasmas. FACET-II at SLAC plays a double
role, since it is both a beam-driven plasma-wakefield facility and the host of E-320, the closest present
analogue of the electron-beam route of Sec.~\ref{sec:theory}~\cite{Yakimenko2019,Salgado2022,E320AAC2026}.
LUXE at DESY~\cite{LUXE2021} and BIREF@HIBEF at the European XFEL~\cite{HIBEF2024} are dedicated
strong-field QED experiments with conventional accelerators, and they provide independent benchmarks
against which plasma-based results can be compared. For HIBEF parameters the vacuum-birefringence signal
is expected to be background dominated~\cite{HIBEF2024}, which shows directly why control of the classical
background and of the field experienced by the probe, Eqs.~(\ref{eq:nbound}) and (\ref{eq:R}), is central
to verification.

\section{Coherent accumulation of QED signals in structured plasmas}\label{sec:theory}

The purpose of this section is to establish, within a single consistent description, the conditions under
which a structured plasma can support a quantitative verification of strong-field QED. We begin with an
effective action that combines the electromagnetic field, the relativistic plasma response and the
leading-order QED correction, derive from it the field and propagation equations, and then use them to
identify which interaction geometries allow a weak QED contribution to accumulate, how much plasma
structuring can gain, which background it introduces, and how these elements combine into a verification
criterion.

Throughout, we use Heaviside--Lorentz natural units ($\hbar=c=\varepsilon_0=1$, $\alpha=e^2/4\pi$) in
field-theoretical expressions, SI units in numerical estimates, and the metric $(+,-,-,-)$. The total action
of the system is
\begin{equation}
S=\int \dd^4x\,\big(\mathcal{L}_{\rm EM}+\mathcal{L}_{\rm int}+\mathcal{L}_{\rm HE}\big)+S_{\rm pl},
\label{eq:action}
\end{equation}
where $\mathcal{L}_{\rm EM}=-\tfrac14F_{\mu\nu}F^{\mu\nu}$ is the Maxwell Lagrangian, $\mathcal{L}_{\rm int}=-J_\mu A^\mu$ couples
the field to the plasma current, and $S_{\rm pl}$ describes the relativistic electron fluid, with the ions treated
as an immobile background on femtosecond time scales. For fields that vary slowly on the Compton scale
and satisfy $|\bm E|,|\bm B|\ll\ES$, the leading QED correction is the Heisenberg--Euler
Lagrangian~\cite{Heisenberg1936,Dittrich2000}
\begin{align}
\mathcal{L}_{\rm HE}&=\frac{\alpha^2}{90\,m_e^4}\Big[(F_{\mu\nu}F^{\mu\nu})^2+\tfrac74(F_{\mu\nu}\tilde F^{\mu\nu})^2\Big]\nonumber\\
&=\frac{2\alpha^2}{45\,m_e^4}\Big[(\bm E^2-\bm B^2)^2+7(\bm E\cdot\bm B)^2\Big].
\label{eq:HE}
\end{align}
Varying Eq.~(\ref{eq:action}) with respect to $A_\mu$ yields the generalised Maxwell equations
\begin{equation}
\partial_\mu F^{\mu\nu}=J^\nu+J^\nu_{\rm vac},\qquad
J^\nu_{\rm vac}=\big(-\nabla\!\cdot\!\bm P,\;\partial_t\bm P+\nabla\!\times\!\bm M\big),
\label{eq:maxwell}
\end{equation}
in which the quantum vacuum acts as a nonlinear medium with polarisation
$\bm P=\partial\mathcal{L}_{\rm HE}/\partial\bm E$ and magnetisation $\bm M=\partial\mathcal{L}_{\rm HE}/\partial\bm B$,
\begin{align}
\bm P&=\tfrac{2\alpha^2}{45m_e^4}\big[4(\bm E^2-\bm B^2)\bm E+14(\bm E\cdot\bm B)\bm B\big],\nonumber\\
\bm M&=\tfrac{2\alpha^2}{45m_e^4}\big[-4(\bm E^2-\bm B^2)\bm B+14(\bm E\cdot\bm B)\bm E\big].
\label{eq:PM}
\end{align}

The plasma is described as a cold relativistic electron fluid with proper density $n$ and four-velocity
$u^\mu=\gamma(1,\bm v)$, governed by the continuity and momentum equations
\begin{equation}
\partial_\mu(n u^\mu)=0,\qquad m_e u^\nu\partial_\nu u^\mu=-e\,F^{\mu\nu}u_\nu .
\label{eq:fluid}
\end{equation}
The corresponding current is $J^\mu=-e\,n\,u^\mu=-e\,n_e(1,\bm v)$, where $n_e=\gamma n$ is the laboratory density.
For a laser of frequency $\omega$, the local plasma frequency
$\omega_p^2(\bm r)=e^2n_e(\bm r)/(\varepsilon_0m_e\langle\gamma\rangle)$ defines the effective dielectric response
\begin{equation}
\varepsilon_{\rm eff}(\bm r)=1-\frac{\omega_p^2(\bm r)}{\omega^2},\qquad n_e(\bm r)=n_0+\delta n(\bm r),
\label{eq:eps}
\end{equation}
so that the structure of the plasma enters the problem entirely through the density profile $\delta n(\bm r)$.
This is the quantity an experiment can shape, for example with a capillary discharge or a laser-produced
channel.

To describe the propagation of the laser, we write the vector potential as
$\bm A=\tfrac12\hat{\bm e}A(\bm r_\perp,z,t)e^{i(kz-\omega t)}+{\rm c.c.}$ and apply the slowly varying envelope
approximation, which gives
\begin{equation}
2ik\,\partial_zA+\nabla_\perp^2A+k^2\big(\varepsilon_{\rm eff}-1\big)A=\mathcal{N}_{\rm NL}+\mathcal{N}_{\rm QED}.
\label{eq:master}
\end{equation}
Here $\mathcal{N}_{\rm NL}=-k^2\delta\varepsilon_{\rm NL}A$, with
$\delta\varepsilon_{\rm NL}\simeq(\omega_p^2/\omega^2)(1-\langle\gamma\rangle^{-1}+\delta n_e/n_e)$, contains the relativistic and
ponderomotive plasma nonlinearities~\cite{Sprangle1990,Esarey2009}. The QED term follows from the induced
vacuum polarisation of Eq.~(\ref{eq:PM}) and takes the form
\begin{equation}
\mathcal{N}_{\rm QED}=-2k^2\,\delta n_{\rm QED}\,A ,
\label{eq:NQED}
\end{equation}
where $\delta n_{\rm QED}$ is the change of the vacuum refractive index seen by the field component under
consideration. Equation~(\ref{eq:master}) shows that the structured plasma acts on the propagation operator
through the spatial dependence of $\varepsilon_{\rm eff}$, and therefore controls diffraction, dispersion and phase
matching at the same time. A parabolic channel $\delta n=\Delta n\,r^2/r_{\rm ch}^2$, for instance, guides a matched
Gaussian mode of radius $w_m=(\pi r_e\Delta n/r_{\rm ch}^2)^{-1/4}$ at constant
intensity~\cite{Esarey2009,Durfee1993,Leemans2006,Gonsalves2019}.

The effectiveness of such a configuration is determined not only by the peak intensity but also by the
distance over which the field remains strong and phase coherent. We quantify this distance through the
effective high-field interaction length
\begin{equation}
\Leff=\int_0^L\Theta\!\left[I(z)-I_{\rm th}\right]\dd z ,
\label{eq:Leff}
\end{equation}
where $I(z)$ is the on-axis intensity, $I_{\rm th}$ is the intensity above which the nonlinear interaction becomes
relevant, and $\Theta$ is the Heaviside function. For a region in which $I>I_{\rm th}$ between $z_1$ and $z_2$, this
reduces simply to $\Leff=z_2-z_1$. In vacuum, the natural reference scale is the Rayleigh length
$z_R=\pi w_0^2/\lambda$, over which the beam radius grows as $w(z)=w_0\sqrt{1+(z/z_R)^2}$ and the field rapidly
loses its strength. A structured plasma is useful when it maintains the high-field region over a longer
distance, that is, when
\begin{equation}
\mathcal{G}_L=\frac{\Leff}{z_R}>1 .
\label{eq:GL}
\end{equation}
Since a phase accumulates in proportion to the field strength rather than to a threshold, we also use the
intensity-weighted length $\Leff^{(I)}=\int I(z)\,\dd z/I_0$, which is the quantity that enters the observables
discussed below.

A longer interaction region is, however, not sufficient by itself. The QED contribution accumulated along
the interaction can be written schematically as
\begin{equation}
\Delta\phi_{\rm QED}\sim\int_0^L\kappa_{\rm QED}(z)\,e^{i\Delta k(z)z}\,\dd z ,
\label{eq:qedphase}
\end{equation}
where $\kappa_{\rm QED}$ is the local QED response and $\Delta k$ is the phase mismatch between the interacting field
components. Only in the phase-matched regime, $|\Delta k|\Leff\ll1$, does the phase factor remain nearly constant,
so that $\Delta\phi_{\rm QED}\simeq\kappa_{\rm QED}\Leff$ grows linearly with the interaction length. An enhancement therefore
requires both $\Leff>z_R$ and $|\Delta k|\Leff\ll1$. As we now show, these two conditions can be exploited only in
specific interaction geometries.

The first and most important restriction concerns a single laser pulse propagating on its own. For a
plane wave in vacuum both field invariants vanish, $\mathcal{F}=\tfrac14F_{\mu\nu}F^{\mu\nu}=0$ and
$\mathcal{G}_{\rm inv}=\tfrac14F_{\mu\nu}\tilde F^{\mu\nu}=0$, so that $\bm P=\bm M=0$ and the pulse does not interact with the
vacuum through itself, however long $\Leff$ may be. In a plasma the photon acquires an effective mass and
$\bm E^2-\bm B^2\simeq(\omega_p^2/\omega^2)\bm E^2$, so a self-interaction becomes possible, but Eq.~(\ref{eq:PM}) shows that
it is extremely small, $\delta n_{\rm QED}^{\rm self}\sim4c_1(n_e/n_c)E_0^2$ with $c_1=2\alpha^2/45m_e^4$. Comparing it with the
relativistic plasma nonlinearity $\delta n_{\rm rel}\sim(n_e/n_c)a_0^2/8$ gives
\begin{equation}
\frac{\delta n_{\rm QED}^{\rm self}}{\delta n_{\rm rel}}\simeq\frac{32\alpha}{90\pi}\Big(\frac{\hbar\omega}{m_ec^2}\Big)^2\approx8\times10^{-15}
\label{eq:nogo}
\end{equation}
at $\lambda=0.8~\mu$m. This ratio is independent of the plasma density and grows only as $\sim\!10^{-14}a_0^2$ for
$a_0\gg1$. The self-phase of a guided pulse is therefore always dominated by classical plasma physics, and
a verification of strong-field QED requires a second field propagating in a different direction, namely a
counter-propagating photon probe or an ultra-relativistic electron beam.

\begin{figure}[t]
\centering
\includegraphics[width=\columnwidth]{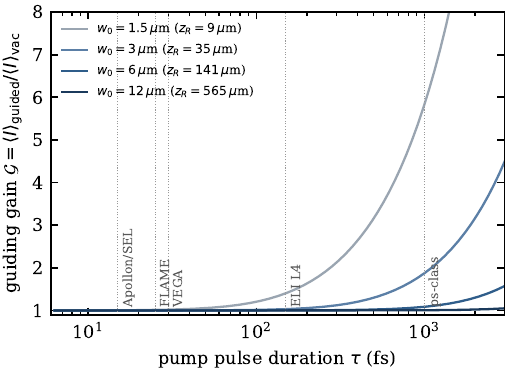}
\caption{Gain $\mathcal{G}$ of the intensity-weighted effective interaction length, Eq.~(\ref{eq:gain}), for a
counter-propagating probe, versus pump duration, for several vacuum waists ($\lambda=0.8~\mu$m). Vertical lines
mark representative pulse durations. The vacuum-birefringence signal scales as $\mathcal{G}^2$.}
\label{fig:gain}
\end{figure}

We therefore consider a probe of frequency $\omega_X$ counter-propagating against a linearly polarised pump
of peak field $E_0$. In this geometry Eqs.~(\ref{eq:HE})--(\ref{eq:PM}) give the two eigen-indices of the
polarised vacuum~\cite{Heinzl2006}
\begin{align}
n_\pm&=1+\frac{\alpha}{45\pi}(11\pm3)\Big(\frac{E_0}{\ES}\Big)^2,\nonumber\\
\Delta n&\equiv\delta n_{\rm QED}=\frac{2\alpha}{15\pi}\Big(\frac{E_0}{\ES}\Big)^2,
\label{eq:dn}
\end{align}
whose difference $\Delta n$ is the source of vacuum birefringence. Because the probe and the pump approach
each other at a relative velocity $2c$, a given probe photon crosses the pump in a time $\tau/2$ and travels a
distance $c\tau/2$ in the laboratory frame. The interaction length relevant to the probe is therefore bounded
by the pump duration, $\Leff\le c\tau/2$, regardless of how long the high-field channel is, and the collision
occupies the region $|z|\le c\tau/4$ around the focus. In vacuum the intensity across this region decreases as
$I_0/(1+z^2/z_R^2)$, whereas in a matched channel it remains constant. The ratio of the intensity-weighted
interaction lengths in the two cases is
\begin{equation}
\mathcal{G}\equiv\frac{\Leff^{(I)}\big|_{\rm guided}}{\Leff^{(I)}\big|_{\rm vac}}=\frac{x}{\arctan x},\qquad x=\frac{c\tau}{4z_R},
\label{eq:gain}
\end{equation}
at equal peak intensity, as shown in Fig.~\ref{fig:gain}. Equation~(\ref{eq:gain}) gives a precise form to the
criterion of Eq.~(\ref{eq:GL}) for the counter-propagating geometry. When the pump is shorter than the focal
depth, $\mathcal{G}\to1+x^2/3$ and guiding brings no appreciable gain, while for long pulses $\mathcal{G}\to2x/\pi$ grows
linearly with the pulse duration. For 15--30~fs pulses focused to $w_0\gtrsim3~\mu$m one finds $\mathcal{G}-1<10^{-2}$, for
pulses of $\sim\!150$~fs (ELI L4 class) at $w_0=1.5~\mu$m $\mathcal{G}\simeq1.4$, and for 0.5--1~ps pulses at tight focus
$\mathcal{G}\simeq2$--$6$. Since in this geometry the probe and the QED polarisation it samples move together,
$\Delta k=0$ and the accumulation is automatically phase matched.

For femtosecond pumps, for which $\mathcal{G}\simeq1$, the main benefit of guiding lies elsewhere, in the robustness
of the interaction. A timing offset $\Delta t$ between probe and pump shifts the collision point by $c\Delta t/2$. In
vacuum this reduces the experienced intensity by a factor $[1+(c\Delta t/2z_R)^2]^{-1}$, whereas in a channel of
length $L_{\rm ch}\gg c\Delta t$ the intensity is unchanged. The channel thus turns timing jitter from a source of
fluctuations in $\chie$ into a mere displacement of the interaction point. The price to pay is that matched
spots in practical channels, typically $w_m\sim10$--$30~\mu$m, are larger than the tightest vacuum foci, so guiding
trades peak $a_0$ for reproducibility. This trade is favourable for precision measurements of spectra and
rates at a well-defined $\chie$, but not for threshold processes whose rate depends exponentially on the peak
field.

A different situation arises when the QED signal is generated at a new frequency or in a different mode,
as in vacuum four-wave mixing or in harmonic signatures. Plasma dispersion then produces a finite
mismatch $\Delta k\neq0$, and the integral in Eq.~(\ref{eq:qedphase}) oscillates instead of growing. A periodic density
modulation $\delta n(z)=\sum_G\tilde n_G\,e^{iGz}$ can restore coherence through quasi-phase matching, $\Delta k-G=0$, so
that the signal again grows linearly with $\Leff$. The same modulation, however, also couples the transverse
guided modes $\psi_n(\bm r_\perp)$ of the channel, with propagation constants $\beta_n$, through the coefficients
\begin{equation}
\kappa_{nm}^{(G)}=\frac{k^2}{2\beta_n}\frac{\int\psi_n^*\,\frac{\tilde n_G}{n_c}\,\psi_m\,\dd^2r_\perp}{\int|\psi_n|^2\dd^2r_\perp}.
\label{eq:kappa}
\end{equation}
The mode amplitudes then obey the Floquet system
$\dd a_n/\dd z=i\sum_{m,G}\kappa_{nm}^{(G)}a_m e^{i(\beta_m-\beta_n+G)z}$, in which resonances $\beta_n-\beta_m=G$ transfer
energy between modes and modulate the on-axis intensity, reintroducing the very field non-uniformity that
guiding is meant to remove. The design of a periodic channel must therefore satisfy two requirements at
once. The period must be chosen to phase-match the QED signal, and the Floquet exponents of the secular
matrix must remain real, so that the pump propagates stably without mode beating. In practice this is done
by computing the density modulation $\delta n(z)$ and its Fourier components $\tilde n_G$, determining the guided modes
$\psi_n$, evaluating the coupling coefficients $\kappa_{nm}^{(G)}$, constructing the secular matrix and its Floquet
exponents, and finally validating the design with full particle-in-cell or Maxwell--fluid simulations.

Introducing a plasma into the interaction region also introduces a classical background, which must
remain below the QED signal. An isotropic plasma produces only a polarisation-independent phase shift, but
electrons oscillating in the pump respond anisotropically, with an effective mass $m_e\gamma^3$ along their
velocity and $m_e\gamma$ across it, and therefore generate a classical birefringence. For a probe with
$\omega_X\gg\omega$ this contribution is
\begin{equation}
\Delta n_{\rm pl}\simeq\kappa\,\frac{n_e}{2n_c^{(X)}}\frac{1}{\langle\gamma\rangle},\qquad n_c^{(X)}=\frac{\varepsilon_0m_e\omega_X^2}{e^2},
\label{eq:bkg}
\end{equation}
where $\kappa=\mathcal{O}(1)$ and $\langle\gamma\rangle\sim a_0$ for $a_0\gg1$. Requiring that the QED effect dominate,
$\Delta n\gtrsim\Delta n_{\rm pl}$, sets an upper bound on the plasma density,
\begin{equation}
n_e\lesssim\frac{4\alpha}{15\pi\kappa}\Big(\frac{\hbar\omega}{m_ec^2}\Big)^2n_c^{(X)}a_0^3\approx4\times10^{14}a_0^3~{\rm cm^{-3}},
\label{eq:nbound}
\end{equation}
evaluated for $\hbar\omega_X=10$~keV. At $a_0\sim100$ this allows densities up to $\sim\!4\times10^{20}$~cm$^{-3}$, well above
those of typical guiding channels, and ponderomotive cavitation further depletes electrons from the
high-field region. For optical probes, by contrast, the bound is lower by a factor $\sim\!4\times10^7$ and falls to
$n_e\lesssim10^{13}$~cm$^{-3}$ at $a_0=100$. Optical birefringence measurements must therefore be performed in
vacuum, and hard-X-ray probes are the only option compatible with a plasma environment.

The electron-beam route is characterised by the quantum nonlinearity parameter. For an electron of
four-momentum $p^\mu$ it reads
\begin{equation}
\chie=\frac{e\hbar}{m_e^3c^4}\sqrt{-(F_{\mu\nu}p^\nu)^2}\simeq2\gamma a_0\frac{\hbar\omega}{m_ec^2}\quad(\text{head-on}),
\label{eq:chi}
\end{equation}
and measures the field in the rest frame of the electron in units of $\ES$. The laser strength $a_0$ controls
the classical nonlinearity of the interaction, $\chie$ controls quantum recoil and stochastic emission, with the
emitted power reduced by a factor $\simeq1-\tfrac{55\sqrt3}{16}\chie$ for $\chie\ll1$~\cite{Ritus1985,DiPiazza2012}, and the
product $R_c=\alpha a_0\chie$ determines the importance of radiation reaction~\cite{DiPiazza2012,Gonoskov2022}. The
strong-field regime corresponds to $\chie\gtrsim1$. The number of photons emitted per electron scales as
$N_\gamma\sim\alpha a_0N_{\rm cyc}$, where $N_{\rm cyc}$ is the number of laser cycles within $\Leff$, so the gain $\mathcal{G}$ enters the
electron channel in exactly the same way as it enters the probe phase. Pairs are then created by the
emitted photons at a rate proportional to $\exp[-8/(3\chi_\gamma)]$ for $\chi_\gamma\ll1$~\cite{Ritus1985}.

These results can now be combined into a single criterion for verification. The QED phase accumulated by
the probe and the corresponding classical plasma phase are
\begin{align}
\Delta\phi_{\rm QED}&=\frac{\omega_X}{c}\int_0^{\Leff}\Delta n(z)\,\dd z,\nonumber\\
\Delta\phi_{\rm pl}&=\frac{\omega_X}{c}\int_0^{\Leff}\Delta n_{\rm pl}(z)\,\dd z ,
\label{eq:phases}
\end{align}
and the resulting probe ellipticity is $\delta=\tfrac12\Delta\phi_{\rm QED}$. We consider a QED prediction to be
verified when the measured observable $O$, which may be an ellipticity, a spectral moment or a yield,
agrees with the QED value $O_{\rm QED}$ and excludes the classical value $O_{\rm cl}$ with a significance
\begin{equation}
\mathcal{R}=\frac{|O_{\rm QED}-O_{\rm cl}|}{\sqrt{\sigma_{\rm exp}^2+\sigma_{\rm pl}^2+\big(\partial O/\partial\chie\big)^2\sigma_\chi^2}}\gtrsim5,
\label{eq:R}
\end{equation}
where $\sigma_{\rm exp}$ is the experimental uncertainty, $\sigma_{\rm pl}$ is the uncertainty of the classical plasma response,
and $\sigma_\chi$ is the shot-to-shot spread of the experienced $\chie$. The threshold is chosen by analogy with the
$5\sigma$ convention and can be adapted to the specific measurement. In the coherent limit
$\Delta\phi_{\rm QED}\propto\Leff^{(I)}$, so an extended and phase-matched interaction region converts a small local
vacuum-polarisation correction into an accessible accumulated signal. For vacuum birefringence, the number
of polarisation-flipped photons is $N_{\rm flip}=N_X\delta^2\mathcal{G}^2$, which must be compared with the leakage $N_X\mathcal{P}$
of a polarimeter of purity $\mathcal{P}$~\cite{Marx2013}.

Equation~(\ref{eq:R}) makes explicit how a structured plasma contributes to verification. It increases the
numerator by extending the effective interaction length and preserving phase matching, it reduces $\sigma_\chi$
by providing guided and synchronised collisions, and it keeps $\sigma_{\rm pl}$ small as long as the density
satisfies the bound of Eq.~(\ref{eq:nbound}). A verification of the proposed mechanism therefore requires the
simultaneous evaluation of $\chie$, $\Leff$ and $\mathcal{G}$, of the phase-matching and Floquet-stability conditions, and
of the QED observable relative to the classical plasma contribution. A self-consistent solution of the
coupled Maxwell--relativistic-plasma equations, including the Heisenberg--Euler correction, the QED
emission rates and radiation reaction, then determines whether a given structured configuration can
deliver a statistically significant verification of strong-field QED.

\section{Estimated experimental parameters}\label{sec:params}

\begin{figure}[t]
\centering
\includegraphics[width=\columnwidth]{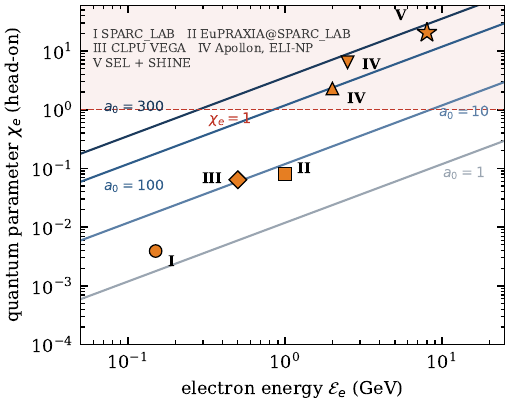}
\caption{Quantum parameter $\chie$ for head-on collisions versus electron energy for several $a_0$
($\hbar\omega=1.55$~eV). Markers: operating points of the five stages (Table~\ref{tab:params}). Shaded: $\chie>1$.}
\label{fig:chi}
\end{figure}

The roadmap follows a progressive increase in electron energy, laser power and field strength
(Table~\ref{tab:params}, Fig.~\ref{fig:chi}). At SPARC\_LAB, electron beams of 100--200~MeV provide the
initial platform for controlled beam--plasma experiments. EuPRAXIA@SPARC\_LAB extends this to
$\sim$1~GeV, within a EuPRAXIA programme targeting 1--5~GeV beams, with peak currents of $\sim$2~kA, bunch
charges of $\sim$30~pC, durations of $\sim$7--13~fs and normalised emittances of $\sim$0.5--1.1~mm\,mrad~\cite{Ferrario2018,EuPRAXIA2020};
these are suited to plasma shaping, beam transport, stability studies and the extension of $\Leff$.

At CLPU, the VEGA system provides 20~TW, 200~TW and 1~PW channels with $\sim$25--30~fs pulses; VEGA-3
reaches $\sim\!2.5\times10^{20}$~W/cm$^2$~\cite{Ehret2023}, enabling laser-produced plasma channels, target structuring,
electron acceleration and diagnostic development before multi-petawatt fields are used. Apollon is
designed for 10~PW with $\sim$150~J in 15~fs and peak intensities above $2\times10^{22}$~W/cm$^2$, plus auxiliary beams for
pump--probe measurements~\cite{Papadopoulos2016}; its main beam has been commissioned at the 2~PW level,
with dual-beam operation demonstrated~\cite{Yao2024}, and multi-PW operation up to $\sim$3.7~PW has been
reported~\cite{Gobert2025}. ELI Beamlines operates the 10-PW-class L4 laser with
$\sim$150~fs pulses at up to one shot per minute, and ELI-NP provides two synchronised 10~PW arms~\cite{Tanaka2020};
the dual-arm geometry is particularly suited to pump--probe and polarisation-sensitive measurements, and
the longer L4 pulses are where Eq.~(\ref{eq:gain}) predicts a non-trivial gain in $\Leff$. SEL, under construction, targets $\sim$100~PW
with sub-15~fs, kJ-class pulses and intensities above $10^{23}$~W/cm$^2$, combined with the 8~GeV SHINE
XFEL (0.4--25~keV)~\cite{Cartlidge2018,Zhao2024}. With conventional accelerators, E-320 at FACET-II
(10--13~GeV electrons, $a_0\sim1$--$10$) and the planned LUXE (16.5~GeV) reach $\chie\sim1$ at modest laser power,
illustrating that electron energy and laser intensity are interchangeable through Eq.~(\ref{eq:chi}), whereas
AWAKE offers a route to plasma-accelerated beams over very long distances~\cite{AWAKE2022}.

\begin{table*}[t]
\caption{Representative parameters and derived quantities for each stage ($\lambda=0.8~\mu$m). Intensities are design or
demonstrated values from the cited references; electron energies are demonstrated or anticipated.
$a_0=0.855\,\lambda[\mu{\rm m}]\sqrt{I/10^{18}\,{\rm W\,cm^{-2}}}$; $\chie$ from Eq.~(\ref{eq:chi}); $\Delta n$ from Eq.~(\ref{eq:dn}).}
\label{tab:params}
\centering
\begin{ruledtabular}
\setlength{\tabcolsep}{4pt}\footnotesize
\begin{tabular}{lllcccccc}
Stage & Facility & Laser & $I$ (W/cm$^2$) & $a_0$ & $\mathcal{E}_e$ (GeV) & $\chie$ & $R_c=\alpha a_0\chie$ & $\Delta n$ \\
\hline
I   & SPARC\_LAB (INFN-LNF)   & FLAME, 200 TW, 25 fs     & $1\times10^{19}$   & 2.2  & 0.15 & $3.9\times10^{-3}$ & $6\times10^{-5}$ & $1.3\times10^{-14}$\\
II  & EuPRAXIA@SPARC\_LAB     & FLAME, 200 TW, 25 fs     & $1\times10^{20}$   & 6.8  & 1.0  & 0.08 & $4\times10^{-3}$ & $1.3\times10^{-13}$\\
III & CLPU                    & VEGA-3, 1 PW, 30 fs      & $2.5\times10^{20}$ & 10.8 & 0.5  & 0.06 & $5\times10^{-3}$ & $3.3\times10^{-13}$\\
IV  & Apollon                 & 10 PW, 15 fs (design)    & $2\times10^{22}$   & 97   & 2.0  & 2.3  & 1.6 & $2.7\times10^{-11}$\\
IV  & ELI-NP                  & 2$\times$10 PW           & $1\times10^{23}$   & 216  & 2.5  & 6.4  & 10  & $1.3\times10^{-10}$\\
V   & SEL + SHINE             & 100 PW (design)          & $1\times10^{23}$   & 216  & 8.0  & 20   & 32  & $1.3\times10^{-10}$\\
\end{tabular}
\end{ruledtabular}
\end{table*}

\paragraph*{Sensitivity estimate.}
For a 15~fs, $10^{23}$~W/cm$^2$ pump ($a_0\simeq216$, $\Delta n\simeq1.3\times10^{-10}$) probed by 12.4~keV photons over
$\Leff=c\tau/2=2.25~\mu$m, Eq.~(\ref{eq:phases}) gives $\delta\simeq7.6\times10^{-6}$ and $\delta^2\simeq6\times10^{-11}$, comparable to the best
demonstrated polarisation purities~\cite{Marx2013}. Vacuum birefringence thus remains at the edge of
verification even at 100~PW, and every factor in $N_{\rm flip}=N_X\delta^2\mathcal{G}^2$ matters. Plasma structuring
contributes in two ways. First, where $c\tau/2$ exceeds the focal depth, extending $\Leff$ by a factor
$\mathcal{G}\sim3$--$10$ (ps-class pumps at tight focus) raises the birefringence signal by $\mathcal{G}^2\sim10$--$100$, i.e.\ one to
two orders of magnitude. Second, for femtosecond pumps, where $\mathcal{G}\simeq1$, the gain comes from the
denominator of Eq.~(\ref{eq:R}): removing the timing contribution to $\sigma_\chi$ and narrowing the electron-energy
distribution can make $\mathcal{R}$ limited by statistics rather than by field uncertainty. The claimed
improvement is therefore conditional on geometry, and Eqs.~(\ref{eq:gain}) and (\ref{eq:R}) specify when it applies.

\section{Conclusions}\label{sec:conclusions}

We have proposed a new route to verifying strong-field QED, in which structured relativistic plasmas
are designed as part of the measurement so that QED predictions can be tested quantitatively. The
unified Maxwell--plasma--Heisenberg--Euler framework yields the conditions for this route: coherent
accumulation over the effective interaction length requires a counter-propagating probe or electron beam,
since a single guided pulse has a QED self-interaction $\sim\!10^{-14}$ below the plasma nonlinearity; the
intensity-weighted interaction length is then enhanced by $\mathcal{G}=x/\arctan x$, significant for pulses longer than
the focal depth; periodic structuring can phase-match signals generated at new frequencies, subject to
Floquet stability of the guided pump; the classical plasma birefringence is negligible for hard-X-ray probes
below Eq.~(\ref{eq:nbound}); and the verification figure of merit, Eq.~(\ref{eq:R}), makes explicit the role of the
shot-to-shot field spread. The staged roadmap, from SPARC\_LAB at INFN-LNF and
EuPRAXIA@SPARC\_LAB, with PACRI, AWAKE and FACET-II, through CLPU, to ELI, Apollon, SEL and future exawatt
facilities, benchmarked against dedicated experiments such as E-320, LUXE and HIBEF, validates each ingredient
in turn, and verification is achieved at each stage when the measured observable agrees with QED and
excludes the classical prediction with $\mathcal{R}\gtrsim5$. The next step is a self-consistent particle-in-cell study,
including QED emission, pair creation and radiation reaction~\cite{Gonoskov2022}, to determine for each
stage the achievable $\Leff$, $\sigma_\chi$ and $\mathcal{R}$.

\begin{acknowledgments}
The research leading to these results has received funding from EuPRAXIA (Grant Agreement
No.~101079773) and PACRI (Grant Agreement No.~101188004), European Union Horizon Europe
INFRA research and innovation programme.
\end{acknowledgments}

\ifrevtex\else\section*{References}\fi

\end{document}